\documentclass[12pt,a4paper,fleqn]{article}
\usepackage[T1]{fontenc}
\usepackage{ae,aecompl}
\usepackage[english]{babel}
\usepackage{float}
\usepackage[dvipsnames]{xcolor}
\usepackage{pstricks,psfrag,pst-plot}
\usepackage{amsmath}
\usepackage{amsfonts}
\usepackage{graphics}
\usepackage{epsfig}
\usepackage{psfrag}
\usepackage{pst-3dplot}
\usepackage{latexsym}
\usepackage{upgreek}
\usepackage[colorlinks=true,allcolors=blue]{hyperref}
\usepackage[sort&compress]{natbib}
\usepackage{afterpage}
\usepackage[a4paper, margin=25mm]{geometry}
\usepackage{comment}
\usepackage{algorithm}
\usepackage{algpseudocode}
\usepackage{todonotes}

\hypersetup{
	pdftitle={Grain boundary facet migration: Force transmission, junction kinetics and admissibility},
	pdfsubject={Grain boundary migration},
	pdfauthor={H{\aa}kan Hallberg},
	pdfkeywords={Grain boundary, Grain boundary migration},
	pdflang={en-US}
}

\newcommand{\bm}[1]{\mbox{\boldmath $#1$}}	

\usepackage{fancyhdr}
\usepackage{multicol}
\usepackage{sectsty}

\psset{unit=1mm}

\allsectionsfont{\sffamily\fontsize{12}{0}\selectfont}

\psset{unit=1mm}

\title{\bf \sffamily \Large Grain boundary facet migration: Force transmission, junction kinetics and admissibility}

\author{\sffamily \large H{\aa}kan Hallberg$^{\dagger}$\footnote{Corresponding author: hakan.hallberg@solid.lth.se}, Gregory S. Rohrer$^{\ddagger}$ \\
\sffamily \normalsize $^{\dagger}$Division of Solid Mechanics, Lund University, P.O. Box 118, SE-221 00 Lund, Sweden \\
\sffamily \normalsize $^{\ddagger}$Department of Materials Science and Engineering, Carnegie Mellon University, \\
\sffamily \normalsize Pittsburgh, PA 15213, USA}

\date{}

\begin{document}
\maketitle

\bibliographystyle{plain}

\baselineskip 16pt
\thispagestyle{fancy}

\noindent
\rule{\textwidth}{0.2mm}
\begin{center}
\section*{Abstract}
\end{center}
\noindent
Grain boundary (GB) migration is commonly described by curvature flow, which assigns zero capillary driving force to a geometrically flat segment. Crystallographic facets differ because their capillary driving force is not determined locally by curvature, but depends on the Herring forces transmitted at the two ends of the finite facet. A finite two-dimensional facet bounded by two triple junctions is analyzed. Under Herring equilibrium, the surrounding network determines the endpoint force components and hence the facet driving force. With finite junction mobility, compatibility between facet and junction motion determines these components dynamically, giving additive facet and junction resistances. The dynamically determined endpoint force components are convex combinations of their values under Herring equilibrium, so junction drag can enlarge, but not reduce, the set of instantaneous network force states compatible with the facet. The finite width of the cusp in the orientation-dependent GB energy also imposes an intrinsic upper limit on facet driving force and, for linear kinetics, on the migration speed. In a refinement limit with negligible junction drag, the formulation recovers conventional anisotropic curvature flow. A minimal vertex calculation shows that the effective velocity law remains regular as an endpoint component reaches its cusp limit. \\

\paragraph{Keywords:} {Grain boundary, Grain boundary migration, Grain boundary curvature, Grain boundary stiffness, Triple junction, Crystallographic facet} \\
\noindent
\rule{\textwidth}{0.2mm}

\section{Introduction}\label{sect_intro}
Grain growth is conventionally regarded as a process driven by capillarity, in which the total grain boundary (GB) energy of a polycrystal decreases through migration of its constituent boundaries. Early geometrical descriptions established a close connection between GB migration and boundary curvature \cite{Harker1945,Smith1952}, culminating in the von Neumann--Mullins description of two-dimensional cellular structures \cite{Neumann1952,Mullins1956} and its extension to three dimensions \cite{Macpherson2007}. Within this framework an isotropic GB migrates with a normal velocity proportional to its local curvature, while for an anisotropic boundary the orientation-dependent stiffness enters the capillary driving force \cite{Blixt2022b,Blixt2022c,Du2007,Trautt2005}.

Increasing evidence nevertheless shows that local geometric curvature alone is generally insufficient to predict GB migration. In three-dimensional Ni polycrystals, Bhattacharya et al. \cite{Bhattacharya2021} found no statistically significant correlation between local GB velocity and mean curvature, while Qiu et al. \cite{Qiu2025} showed that coupling between GB migration, shear deformation and internal stresses can produce kinetics differing substantially from mean-curvature flow. A particularly simple case is a geometrically planar GB, for which a local curvature law assigns zero capillary driving force. Such boundaries may, however, still migrate under stress and elastic energy differences \cite{Winning2002,Zhang2004} and migration of initially straight GBs has been observed directly in, for example, Al$_2$O$_3$ \cite{Wei2021,Feng2023}. Geometric curvature, thermodynamic driving force and microscopic migration mechanism are therefore distinct concepts.

This distinction is particularly important for crystallographic facets. Geometric planarity alone does not define a facet. A flat GB may have an orientation, defined by the unit GB normal $\hat{\bm{n}}$, at which the GB energy $\gamma(\hat{\bm{n}})$ is differentiable and is then a smooth interface with zero geometric curvature. Here, the term ``crystallographic facet'' is reserved for a planar GB whose orientation corresponds to a non-differentiable point of $\gamma(\hat{\bm{n}})$. This appears as a cusp in the polar energy plot and corresponds, through the Wulff construction, to a facet of the equilibrium shape. Such cusps and the associated faceted boundaries are well documented experimentally, including roughening and faceting--defaceting transitions \cite{Hsieh1989,Rohrer2011} and inclination-dependent energy measurements resolving individual facet orientations \cite{Kirch2008,Straumal2006}. At a singular orientation, the smooth stiffness expression is not directly applicable. Herring \cite{Herring1951,Herring1951b} treated a plane facet through an infinitesimal parallel displacement of the facet as a whole, while Cahn and Hoffman \cite{Hoffman1972,Cahn1974} formulated anisotropic capillarity in terms of the Cahn--Hoffman vector. Variational treatments further show that the weighted curvature of a finite facet is nonlocal and depends on its extent and on the surrounding interface geometry \cite{Carter1997,Taylor1992b,Taylor2002b}. Zero geometric curvature therefore does not imply zero crystalline capillary driving force. The influence of GB faceting on two-dimensional grain-growth kinetics has also been considered by Rabkin~\cite{Rabkin2005}, who showed that facets can either increase or decrease the coarsening rate depending on their properties.

In a polycrystal, a finite facet is coupled to the surrounding GB network through its terminal junctions. Herring equilibrium constrains the transmitted forces, whereas finite junction mobility permits departures from that balance during migration. General variational frameworks for faceted interfaces and junctions are well established \cite{Hoffman1972,Cahn1974,Carter1997,Taylor2002b,Bellettini2006}. Weighted-mean-curvature formulations likewise determine the driving force of a singular boundary from the geometry and energies of the adjoining interfaces \cite{Taylor1992b}. The focus here is on the additional role of finite terminal-junction mobility, for which the endpoint force components must be determined dynamically and remain within the admissible cusp interval. We therefore ask: \emph{how does the surrounding GB network determine the capillary driving force of a finite crystallographic facet and under what conditions can that facet migrate while retaining its orientation}?

The analysis considers a facet in two dimensions bounded by two triple junctions. The endpoint Herring force components are determined first under Herring equilibrium and then for junctions with finite mobility, which gives the effective migration law together with the conditions for the facet orientation to remain admissible. A geometrical example and a minimal vertex calculation illustrate loss of admissibility, after which the finite facet description is related to conventional anisotropic curvature flow. The analysis concerns the thermodynamic and geometrical origin of the driving force, while atomic shuffling, steps and disconnections may provide the microscopic mechanisms by which the resulting motion is realized \cite{Han2018}.

\section{Capillary driving of smooth and faceted GBs}\label{sect_02}
The capillary relations needed below are summarized first for a smooth interface and then for a crystallographic facet, for which the Cahn--Hoffman vector is not unique and the driving force becomes nonlocal.

\subsection{Smooth interface as a reference case}\label{sect_2_1}
Consider a two-dimensional GB separating two grains of fixed crystallographic orientation. The misorientation is then constant and the GB energy $\gamma$ depends on the GB plane normal alone. The boundary orientation is parameterized by the inclination $\beta$, such that $\gamma(\hat{\bm{n}})=\gamma(\beta)$, with unit tangent $\hat{\bm{t}}$ and unit normal $\hat{\bm{n}}$ given by
\begin{equation}
	\hat{\bm{t}} = \left(\cos\beta,\sin\beta\right), \quad \hat{\bm{n}}=\left(-\sin\beta,\cos\beta\right) .
	\label{eqn_001}
\end{equation}
The capillarity thermodynamics of a general anisotropic interface may be expressed through the Cahn--Hoffman vector $\bm{\xi}(\hat{\bm{n}})=\gamma\hat{\bm{n}}+\nabla_{S^{1}}\gamma$, where $\nabla_{S^{1}}$ denotes differentiation on the unit circle of interface orientations \cite{Hoffman1972,Cahn1974}. Since $\beta$ is the tangent inclination, $\nabla_{S^{1}}\gamma=-\gamma_{,\beta}\hat{\bm{t}}$ and, with $\hat{\bm{l}}$ denoting the out-of-plane unit vector, the in-plane Herring force vector becomes
\begin{equation}
	\bm{h} = \bm{\xi}\times\hat{\bm{l}} = \gamma(\beta)\hat{\bm{t}} + \gamma_{,\beta}(\beta)\hat{\bm{n}} .
	\label{eqn_004}
\end{equation}
For a segment $\mathcal{S}$ of length $l_{\mathcal{S}}$ and energy $E=\int_{\mathcal{S}}\gamma(\beta)ds$ per unit out-of-plane thickness, an infinitesimal variation $\delta\bm{r}(s)$ about the current configuration gives
\begin{equation}
	\delta E = \left[\bm{h}\cdot\delta\bm{r}\right]_{0}^{l_{\mathcal{S}}} - \int_{0}^{l_{\mathcal{S}}}\frac{d\bm{h}}{ds}\cdot\delta\bm{r}ds .
	\label{eqn_007}
\end{equation}
The endpoint term supplies the capillary forces acting at GB junctions, while the distributed term gives the local capillary response of a smooth GB. With the signed curvature $\kappa=d\beta/ds$, differentiation of eq.~(\ref{eqn_004}) gives $d\bm{h}/ds=\Gamma\kappa\hat{\bm{n}}$ and hence the conventional capillary driving force, expressed as an energy density and conjugate to displacement in the $+\hat{\bm{n}}$ direction,
\begin{equation}
	P_{\gamma} = \hat{\bm{n}}\cdot\frac{d\bm{h}}{ds} = \Gamma\kappa, \quad \Gamma = \gamma + \gamma_{,\beta\beta} ,
	\label{eqn_010}
\end{equation}
for a twice differentiable GB energy \cite{Cahn1974,Carter1997}. A smooth planar segment has $\kappa=0$ and therefore $P_{\gamma}=0$.

\subsection{Flat crystallographic facet}\label{sect_2_2}
\begin{figure}[tb!]
	\centering
	\includegraphics{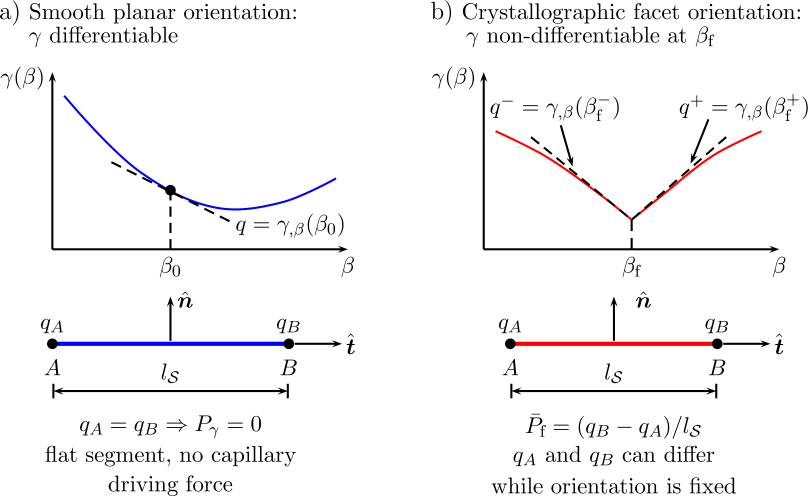}
	\caption{Distinction between a smooth planar grain boundary and a crystallographic facet. (a) At a differentiable orientation $\beta_{0}$, the derivative $q=\gamma_{,\beta}(\beta_{0})$ is unique. A geometrically flat segment therefore has the same normal Herring force component at both endpoints, $q_{A}=q_{B}$, and zero capillary driving force. (b) At the crystallographic facet orientation $\beta_{\text{f}}$, $\gamma(\beta)$ has a cusp with one-sided derivatives $q^{-}$ and $q^{+}$. The endpoint normal Herring force components $q_{A}$ and $q_{B}$ may each take an admissible value within $[q^{-},q^{+}]$ and these values may differ while the facet orientation remains fixed, giving $\bar{P}_{\text{f}}=(q_{B}-q_{A})/l_{\mathcal{S}}$.}
	\label{fig_03}
\end{figure}

A crystallographic facet requires separate consideration. At a facet orientation $\beta_{\text{f}}$ the derivative $\gamma_{,\beta}$ is not uniquely defined, but admits a range of values bounded by the one-sided derivatives, so that the tangential component of the Cahn--Hoffman vector is not unique \cite{Cahn1974,Taylor2002b}. The local expression in eq.~(\ref{eqn_010}) must therefore be replaced by a nonlocal variation of the facet as a whole \cite{Herring1951,Taylor2002b}. As illustrated in Fig.~\ref{fig_03}b, let
\begin{equation}
	q^{-} = \gamma_{,\beta}(\beta^{-}_{\text{f}}), \quad
	q^{+} = \gamma_{,\beta}(\beta^{+}_{\text{f}}), \quad
	q^{-} \le q^{+}, \quad
	\Delta q=q^{+}-q^{-} .
	\label{eqn_014}
\end{equation}
The cusp width $\Delta q$ has a direct geometrical interpretation. The two limiting Cahn--Hoffman vectors at the facet orientation are $\bm{\xi}^{\pm}=\gamma_{\text{f}}\hat{\bm{n}}-q^{\pm}\hat{\bm{t}}$, with $\gamma_{\text{f}}=\gamma(\beta_{\text{f}})$, so that $\bm{\xi}^{+}-\bm{\xi}^{-}=-\Delta q\hat{\bm{t}}$. Hence $\Delta q$ is the length of the straight segment joining these two vectors in $\bm{\xi}$-space. If $\gamma$ is locally convex on both sides of $\beta_{\text{f}}$, so that the Wulff construction removes no nonconvex ears in the neighbourhood of the facet, this segment is also the corresponding facet of the unscaled Wulff shape. If such local nonconvexity is present, $\Delta q$ remains the Cahn--Hoffman jump associated with the cusp, while the extent of the facet on the equilibrium Wulff shape, after nonconvex parts have been removed, need not equal $\Delta q$. Since $\bm{\xi}$ has the same units as $\gamma$, the quantity $\Delta q$ is an energetic length rather than a physical length.

The admissible values are represented by a scalar $q\in[q^{-},q^{+}]$. The corresponding Cahn--Hoffman vector and in-plane Herring force vector on the facet are
\begin{equation}
	\bm{\xi}_{\text{f}} = \gamma_{\text{f}}\hat{\bm{n}} - q\hat{\bm{t}} , \quad
	\bm{h}_{\text{f}} = \bm{\xi}_{\text{f}}\times\hat{\bm{l}} = \gamma_{\text{f}}\hat{\bm{t}} + q\hat{\bm{n}} .
	\label{eqn_017}
\end{equation}
Thus, although $\gamma_{\text{f}}$, $\hat{\bm{t}}$ and $\hat{\bm{n}}$ are constant along a geometrically flat facet, the admissible value $q$ need not be. This is the essential difference from a smooth planar interface, for which $\gamma_{,\beta}$ has one unique value. Cahn and Hoffman showed that this freedom permits a distribution of capillary torque over a facet, while Taylor formulated the corresponding crystalline curvature in terms of nonlocal variations of complete planar segments \cite{Cahn1974,Taylor2002b}.

Consider a flat facet $\mathcal{S}$ of length $l_{\mathcal{S}}$ and let $q_{A}$ and $q_{B}$ denote the normal Herring force component $q=\bm{h}_{\text{f}}\cdot\hat{\bm{n}}$ at its two endpoints $A$ and $B$. For a finite planar facet, the crystalline curvature is determined by the difference between these endpoint force components \cite{Taylor2002b,Bellettini2006}, giving the average capillary driving force
\begin{equation}
	\bar{P}_{\text{f}} = \frac{q_{B} - q_{A}}{l_{\mathcal{S}}}.
	\label{eqn_018}
\end{equation}
A rigid parallel translation at fixed length and orientation does not change the facet energy $E_{\text{f}}=\gamma_{\text{f}} l_{\mathcal{S}}$. A nonzero facet driving force therefore reflects force transmitted through the endpoint Herring components of the surrounding configuration rather than an intrinsic translational energy gradient of the isolated facet. Eq.~(\ref{eqn_018}) is the two-dimensional form of the established crystalline curvature relation for a finite planar segment and the distinction from the smooth planar case, for which the unique orientation derivative implies $q_{A}=q_{B}$, is summarized in Fig.~\ref{fig_03}. The question addressed below is therefore not the existence of crystalline curvature on a flat facet itself, but how the surrounding GB configuration determines $q_{A}$ and $q_{B}$ and how finite mobility of the terminal junctions modifies these values.

\section{A flat facet bounded by two grain boundary junctions}\label{sect_03}
Section~\ref{sect_02} established that the driving force on a flat facet depends on the two endpoint Herring force components, but did not determine them. This section shows how they are determined by the surrounding GB configuration, first when the junctions remain in Herring equilibrium and then when they have finite mobility.

\subsection{Endpoint forces under Herring force balance}\label{sect_3_1}
\begin{figure}[tb!]
	\centering
	\includegraphics[width=50mm]{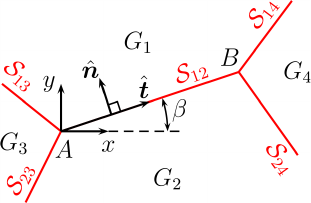}
	\caption{Four grains $G_{1}$, $G_{2}$, $G_{3}$ and $G_{4}$, separated by grain boundaries (GBs). The flat GB segment $\mathcal{S}_{12}$ between grains $G_{1}$ and $G_{2}$ connects the two triple junctions $A$ and $B$, at coordinates $\bm{r}_{A}$ and $\bm{r}_{B}$. It is inclined by $\beta$ relative to the horizontal $x$-direction, with unit tangent $\hat{\bm{t}}=(\bm{r}_{B}-\bm{r}_{A})/|\bm{r}_{B}-\bm{r}_{A}|$ and orthogonal unit normal $\hat{\bm{n}}$.}
	\label{fig_01}
\end{figure}

Consider the minimal two-dimensional GB network in Fig.~\ref{fig_01}, with the notation defined in the corresponding caption. The straight GB segment $\mathcal{S}_{12}$ of length $l_{\mathcal{S}}$ connects the two triple junctions $A$ and $B$. Apart from $\mathcal{S}_{12}$, the two remaining GB segments at each junction are oriented away from the junction when their Herring force vectors are evaluated.

At each junction, define the resultant Herring forces exerted by the surrounding GBs as $\bm{H}_{A}=\bm{h}_{13}^{A}+\bm{h}_{23}^{A}$ and $\bm{H}_{B}=\bm{h}_{14}^{B}+\bm{h}_{24}^{B}$, where each contribution is evaluated from eq.~(\ref{eqn_004}) or, if an adjoining GB is itself faceted, from the corresponding admissible Cahn--Hoffman vector. The endpoint Herring vectors of the central facet follow from eq.~(\ref{eqn_017}) as
\begin{equation}
	\bm{h}_{\text{f}}^{A} = \gamma_{\text{f}}\hat{\bm{t}} + q_{A}\hat{\bm{n}} , \quad
	\bm{h}_{\text{f}}^{B} = \gamma_{\text{f}}\hat{\bm{t}} + q_{B}\hat{\bm{n}} ,
	\label{eqn_026}
\end{equation}
so that $q_{A}$ and $q_{B}$ are the two remaining endpoint degrees of freedom to be determined by the junction conditions. Herring equilibrium requires $\bm{H}_{A}+\bm{h}_{\text{f}}^{A}=\bm{0}$ and $\bm{H}_{B}-\bm{h}_{\text{f}}^{B}=\bm{0}$, whose projections onto $\hat{\bm{n}}$ give
\begin{equation}
	q_{A} = -\bm{H}_{A}\cdot\hat{\bm{n}} , \quad
	q_{B} =  \bm{H}_{B}\cdot\hat{\bm{n}} ,
	\label{eqn_029}
\end{equation}
and hence $\bar{P}_{\text{f}}=(\bm{H}_{A}+\bm{H}_{B})\cdot\hat{\bm{n}}/l_{\mathcal{S}}$ on substitution into eq.~(\ref{eqn_018}). The tangential projections simultaneously require $\bm{H}_{A}\cdot\hat{\bm{t}}=-\gamma_{\text{f}}$ and $\bm{H}_{B}\cdot\hat{\bm{t}}=\gamma_{\text{f}}$. These constrain the junction geometry but do not enter the normal migration relations considered below.

Crystalline curvature flow of networks including triple junctions has been formulated variationally \cite{Bellettini2006}, with junction conditions imposed as equilibrium constraints, and the limit considered here corresponds to that case. Herring equilibrium refers throughout to force balance at the terminal junctions, not to static equilibrium of the complete GB configuration, so the central facet may retain a nonzero crystalline driving force and migrate. The surrounding force balance therefore determines both endpoint force components separately and, through their difference, the capillary driving force of the otherwise flat central facet. The result is nonlocal, so that changing either junction environment changes the driving force on the entire facet. This determination is possible only if both $q_{A}$ and $q_{B}$ lie within $[q^{-},q^{+}]$.

\subsection{Junctions with finite mobility}\label{sect_3_2}
With finite mobility, the terminal junctions need not remain in Herring equilibrium while the facet migrates. The endpoint force components must then accommodate both the capillary response of the facet and the motion of the two junctions. Finite junction mobility is assumed for the remainder of this section.

The departure from Herring equilibrium is measured by the residual forces $\bm{R}_{A}=\bm{H}_{A}+\bm{h}_{\text{f}}^{A}$ and $\bm{R}_{B}=\bm{H}_{B}-\bm{h}_{\text{f}}^{B}$. Assuming isotropic scalar junction mobilities $M_{A}$ and $M_{B}$, linear dissipative kinetics give the junction velocities
\begin{equation}
	\bm{v}_{A} = M_{A}\bm{R}_{A} , \quad \bm{v}_{B} = M_{B}\bm{R}_{B} ,
	\label{eqn_032}
\end{equation}
which is the linear Onsager form associated with a quadratic junction dissipation potential \cite{Onsager1931b,Doi2011}. As $M_{A},M_{B}\rightarrow\infty$ the junctions remain in Herring equilibrium during the motion. The two junctions cannot move independently if the segment between them is to remain a crystallographic facet, since different normal velocities would rotate the segment away from $\beta_{\text{f}}$. Since $\bm{r}_{B}-\bm{r}_{A}=l_{\mathcal{S}}\hat{\bm{t}}$, differentiation with respect to time gives
\begin{equation}
	\bm{v}_{B} - \bm{v}_{A} = \dot{l}_{\mathcal{S}}\hat{\bm{t}} + l_{\mathcal{S}}\dot{\beta}\hat{\bm{n}} ,
	\label{eqn_033}
\end{equation}
where the two terms on the right-hand side describe change of facet length and rotation, respectively. Retaining the facet orientation requires $\dot{\beta}=0$, so that the two junctions share a common normal velocity
\begin{equation}
	v_{\text{f}} = \bm{v}_{A}\cdot\hat{\bm{n}} = \bm{v}_{B}\cdot\hat{\bm{n}} .
	\label{eqn_036}
\end{equation}
Eq.~(\ref{eqn_036}) is the kinematic compatibility condition for migration at fixed facet orientation. The facet may change its length, but its two terminal junctions must share the same normal velocity. The tangential projection of eqs.~(\ref{eqn_032})--(\ref{eqn_033}) gives $\dot{l}_{\mathcal{S}}=M_{B}(\bm{H}_{B}\cdot\hat{\bm{t}}-\gamma_{\text{f}})-M_{A}(\bm{H}_{A}\cdot\hat{\bm{t}}+\gamma_{\text{f}})$, so that the tangential balance determines the instantaneous change in facet length while the normal problem determines translation at fixed orientation. In a fully evolving network, changes in $l_{\mathcal{S}}$ and in the adjoining GB geometry feed back into the normal problem.

Eq.~(\ref{eqn_036}) constrains only the normal components of the terminal junction velocities. Tangential junction motion remains possible and changes the facet length through the relation above. The present two-dimensional description therefore separates normal translation of the facet from lateral growth or shrinkage of its extent. This distinction has an experimental analogue in three-dimensional polycrystals. Xu et al. \cite{Xu2024} found lateral GB area changes to be comparable to normal migration in $\alpha$-Fe, with the lateral contribution exceeding the normal component for 55\% of the measured boundaries. The quantities measured experimentally cannot be identified directly with $\dot{l}_{\mathcal{S}}$ and $v_{\text{f}}$, since the three-dimensional comparison involves an exchanged volume and a change of boundary area rather than a change of length. Both kinematic contributions are nevertheless retained here and the example of Section~\ref{sect_4_4} yields lateral and normal changes of comparable magnitude, consistent with the experimental comparison of Xu et al. \cite{Xu2024}.

\subsection{Finite junction mobility and admissibility}\label{sect_3_3}
What endpoint force components are required to satisfy the compatibility condition in eq.~(\ref{eqn_036})? Introduce the normal components of the two surrounding force resultants,
\begin{equation}
	a = \bm{H}_{A}\cdot\hat{\bm{n}}, \quad
	b = \bm{H}_{B}\cdot\hat{\bm{n}} ,
	\label{eqn_037}
\end{equation}
which isolate the parts of the surrounding network forces that can drive normal facet motion. Projecting eq.~(\ref{eqn_032}) and using eq.~(\ref{eqn_036}) gives $v_{\text{f}}=M_{A}(a+q_{A})$ and $v_{\text{f}}=M_{B}(b-q_{B})$. The facet itself also dissipates and, with a linear facet mobility $M_{\text{f}}$, eq.~(\ref{eqn_018}) gives
\begin{equation}
	v_{\text{f}} = M_{\text{f}}\bar{P}_{\text{f}} = \frac{M_{\text{f}}}{l_{\mathcal{S}}}\left(q_{B}-q_{A}\right) .
	\label{eqn_039}
\end{equation}
Eq.~(\ref{eqn_039}) is a linear response approximation that is not intended to resolve the atomistic mechanism of migration, since disconnection nucleation and propagation may lead to thermally activated or nonlinear kinetics \cite{Han2018}. The endpoint force and admissibility framework does not require linear facet kinetics in principle, but the additive resistance law and the crossover length derived below follow from this linearization.

In the coupled problem, $\bar{P}_{\text{f}}$ is not an additional externally applied force. It is the force per unit facet length transmitted to the facet through the endpoint constraint forces, while $a+b$ is the total normal capillary force supplied by the surrounding network and is partitioned between dissipation at the two junctions and dissipation by facet migration. Compatibility requires all three processes to proceed at the same normal velocity. The coupled relations can equally be obtained from a constrained Onsager principle in which $q_{A}$ and $q_{B}$ emerge as reaction forces enforcing kinematics at fixed facet orientation, as shown in Appendix~\ref{app_A}. Elimination of $q_{A}$ and $q_{B}$ gives
\begin{equation}
	v_{\text{f}} = \frac{a+b}{l_{\mathcal{S}}/M_{\text{f}} + 1/M_{A} + 1/M_{B}} , \quad
	q_{A} = \frac{v_{\text{f}}}{M_{A}} - a, \quad
	q_{B} = b - \frac{v_{\text{f}}}{M_{B}} .
	\label{eqn_040}
\end{equation}
The numerator of the velocity relation is the total normal capillary force supplied by the surrounding network, while its denominator contains the kinetic resistances of the facet and its two terminal junctions. Finite junction mobility therefore adds kinetic resistance relative to Herring equilibrium and, more importantly for the persistence of the facet, changes the normal Herring force components required at the two ends. Because the boundary is to remain at the facet orientation, both dynamically determined components must lie within the admissible interval, so that
\begin{equation}
	q^{-} \le \frac{v_{\text{f}}}{M_{A}} - a \le q^{+} , \quad
	q^{-} \le b - \frac{v_{\text{f}}}{M_{B}} \le q^{+} .
	\label{eqn_042}
\end{equation}
These endpoint conditions are also sufficient to ensure admissibility throughout the facet. Uniform parallel translation requires a constant crystalline driving force $dq/ds=\bar{P}_{\text{f}}$ along the facet, so that the Cahn--Hoffman field consistent with this motion and with the prescribed endpoint values is the affine field $q(s)=q_{A}+v_{\text{f}}s/M_{\text{f}}$ for $0\le s\le l_{\mathcal{S}}$. Because the admissible interval is convex and $q(s)$ interpolates affinely between its endpoint values, $q(s)\in[q^{-},q^{+}]$ everywhere if and only if both $q_{A}$ and $q_{B}$ lie in that interval, so that no additional interior condition is required.

The inequalities in eq.~(\ref{eqn_042}) are the existence conditions for parallel migration at the prescribed crystallographic facet orientation. If either is violated, no admissible endpoint force components can satisfy the coupled facet and junction kinetics and the assumed solution ceases to exist. The role of the surrounding network is therefore twofold. It supplies the capillary driving force for facet translation and, through the finite mobility of the terminal junctions, determines the endpoint Herring force components required to realize that motion.

\section{Consequences and model problems}\label{sect_04}
The migration law derived above depends on the surrounding network only through the total normal force $a+b$, whereas facet admissibility depends on the two endpoint components separately. This distinction, which is not made by a local curvature law, leads to the results below.

\subsection{Kinetic resistance and the cusp bound}\label{sect_4_1}
Introduce the kinetic crossover length
\begin{equation}
	l_{\text{c}} = M_{\text{f}}\left(\frac{1}{M_{A}} + \frac{1}{M_{B}}\right) ,
	\label{eqn_043}
\end{equation}
which is the facet length for which the facet resistance equals the combined resistance of the two terminal junctions.
The facet and junction mobilities have different dimensions since $M_{\text{f}}$ relates boundary velocity to a capillary driving force with units of energy density, whereas $M_{A}$ and $M_{B}$ relate junction velocity to Herring forces with units of energy per area. Thus $M_{\text{f}}/M_{A}$ and $M_{\text{f}}/M_{B}$ have dimensions of length and $l_{\text{c}}$ is a physical kinetic length. For fixed kinetic coefficients, $l_{\mathcal{S}}/l_{\text{c}}$ therefore measures the physical facet size relative to this kinetic length and represents a genuine size effect. With eq.~(\ref{eqn_043}), eq.~(\ref{eqn_040}) then becomes $v_{\text{f}}=M_{\text{f}}(a+b)/(l_{\mathcal{S}}+l_{\text{c}})$, so that finite junction mobility enters as an effective additional length. For $l_{\mathcal{S}}\gg l_{\text{c}}$ the facet contributes most of the resistance and $v_{\text{f}}\approx M_{\text{f}}(a+b)/l_{\mathcal{S}}$, which is the result obtained when junction resistance is negligible. For $l_{\mathcal{S}}\ll l_{\text{c}}$ the facet is comparatively mobile, $v_{\text{f}}\approx(a+b)/(1/M_{A}+1/M_{B})$, and the migration rate is controlled by the junctions. Eq.~(\ref{eqn_039}) gives $q_{B}-q_{A}=l_{\mathcal{S}}v_{\text{f}}/M_{\text{f}}$ and hence $q_{B}-q_{A}\rightarrow 0$ when junction resistance dominates. In this limit the two endpoint components approach one another even though the surrounding junction environments need not be identical. In the opposite limit they approach the values determined under Herring equilibrium.

The ratio $l_{\mathcal{S}}/l_{\text{c}}$ is the facet analogue of the reduced triple junction mobility introduced by Gottstein and Shvindlerman \cite{Gottstein1998,Gottstein2010}, which has been established experimentally in Zn \cite{Czubayko1998} and Al \cite{Protasova2001} and evaluated by molecular dynamics \cite{Upmanyu1999b,Upmanyu2002b}. The distinction here is not the crossover itself, but that the same ratio of kinetic resistances also controls how the network force is distributed between the two facet endpoints and therefore whether the prescribed facet orientation can be retained. Junction drag affects the migration rate, as it does for a smooth boundary. As shown in Section~\ref{sect_4_2}, finite junction resistance also enlarges the region of network force states compatible with persistence of the facet and cannot make a state that is admissible under Herring equilibrium inadmissible.

The finite cusp width $\Delta q$ further limits the driving force that can be transmitted while the GB remains at the facet orientation. Since both endpoint components lie within $[q^{-},q^{+}]$, their difference satisfies $|q_{B}-q_{A}|\le\Delta q$, which together with eq.~(\ref{eqn_018}) gives
\begin{equation}
	|\bar{P}_{\text{f}}| \le \frac{\Delta q}{l_{\mathcal{S}}}, \quad |v_{\text{f}}| \le \frac{M_{\text{f}}\Delta q}{l_{\mathcal{S}}} .
	\label{eqn_048c}
\end{equation}
Through the geometrical interpretation in Section~\ref{sect_2_2}, $\Delta q$ is the magnitude of the Cahn--Hoffman jump across the cusp, so that the maximum capillary driving force is set by this energetic jump divided by the physical facet length. Since $\Delta q$ has the same units as $\gamma$, the ratio $\Delta q/l_{\mathcal{S}}$ has the units of energy density, J~m$^{-3}$. As the cusp closes, $\Delta q\rightarrow 0$ and both bounds vanish, recovering the smooth planar result of Section~\ref{sect_2_2}. The driving force bound is a thermodynamic consequence of the finite cusp width and does not involve the junction mobilities, while the velocity bound follows from the linear facet kinetics and, for a more general monotone relation $v_{\text{f}}=\mathcal{V}_{\text{f}}(\bar{P}_{\text{f}})$, is instead mapped through that kinetic function. Increasing the force supplied by the surrounding network beyond this limit cannot produce a faster facet at fixed orientation. Rather, at least one endpoint component must leave its admissible range and migration at the prescribed facet orientation is no longer possible. Combined with the migration law, the bound gives the equivalent condition $|a+b|\le\Delta q(1+l_{\text{c}}/l_{\mathcal{S}})$ on the total normal network force, so that for $|a+b|>\Delta q$ migration at fixed facet orientation is possible only for $l_{\mathcal{S}}\le\Delta q l_{\text{c}}/(|a+b|-\Delta q)$. These are aggregate bounds based only on the total normal force and the individual endpoint conditions in eq.~(\ref{eqn_042}) may be more restrictive. The bound is nevertheless sharp, since equality corresponds to exhausting the entire cusp interval with one endpoint at $q^{-}$ and the other at $q^{+}$.

\subsection{Admissibility in network force space}\label{sect_4_2}
Eq.~(\ref{eqn_040}) depends on the surrounding network only through $a+b$, so that two configurations with the same total force have the same predicted velocity for fixed mobilities and facet length. The endpoint components, however, depend on $a$ and $b$ separately. Two surrounding networks may therefore produce exactly the same migration velocity while differing in whether the central GB can persist as a crystallographic facet. To make this explicit, introduce the kinetic resistances
\begin{equation}
	r_{\text{f}} = \frac{l_{\mathcal{S}}}{M_{\text{f}}}, \quad
	r_{A} = \frac{1}{M_{A}}, \quad
	r_{B} = \frac{1}{M_{B}}, \quad
	r_{\Sigma} = r_{\text{f}} + r_{A} + r_{B} ,
	\label{eqn_049}
\end{equation}
so that eq.~(\ref{eqn_040}) becomes
\begin{equation}
	v_{\text{f}} = \frac{a+b}{r_{\Sigma}} , \quad
	q_{A} = \frac{r_{A}b - (r_{\text{f}} + r_{B})a}{r_{\Sigma}}, \quad
	q_{B} = \frac{(r_{\text{f}} + r_{A})b - r_{B}a}{r_{\Sigma}} .
	\label{eqn_051}
\end{equation}
Denote by $q_{A}^{\text{eq}}=-a$ and $q_{B}^{\text{eq}}=b$ the endpoint components that would be imposed by Herring equilibrium for the same instantaneous network forces, according to eq.~(\ref{eqn_029}). Eq.~(\ref{eqn_051}) can then be written as
\begin{equation}
	q_{A} = \frac{(r_{\text{f}} + r_{B})q_{A}^{\text{eq}} + r_{A}q_{B}^{\text{eq}}}{r_{\Sigma}}, \quad
	q_{B} = \frac{r_{B}q_{A}^{\text{eq}} + (r_{\text{f}} + r_{A})q_{B}^{\text{eq}}}{r_{\Sigma}} .
	\label{eqn_051h}
\end{equation}
The coefficients in each expression are nonnegative and sum to $r_{\Sigma}$. Both endpoint components for finite junction mobility are therefore convex combinations of the two values at Herring equilibrium. Consequently, for a fixed instantaneous network force state, any configuration that is admissible under Herring equilibrium remains admissible when finite junction resistance is introduced. Junction drag may enlarge the set of force states compatible with the facet, but cannot exclude a state that was already admissible. In the limit $r_{\text{f}}\rightarrow 0$ the two expressions collapse to the same weighted average $(r_{B}q_{A}^{\text{eq}}+r_{A}q_{B}^{\text{eq}})/(r_{A}+r_{B})$, which interprets the limit $q_{B}-q_{A}\rightarrow 0$ obtained above, while in the opposite limit they approach $q_{A}^{\text{eq}}$ and $q_{B}^{\text{eq}}$.

Since $q_{A}$ and $q_{B}$ depend linearly on $a$ and $b$, the four limits $q_{A},q_{B}=q^{\pm}$ are straight lines in the $(a,b)$ plane. For $r_{\text{f}}>0$ the transformation in eq.~(\ref{eqn_051}) is nonsingular and these lines bound a parallelogram, which contains the square of side $\Delta q$ admissible under Herring equilibrium. The transformation has Jacobian magnitude $r_{\text{f}}/r_{\Sigma}$ and the admissible region in the $(q_{A},q_{B})$ plane is a square of area $\Delta q^{2}$, so that the corresponding area in the $(a,b)$ plane is
\begin{equation}
	\mathcal{A}_{\text{adm}} = \Delta q^{2}\frac{r_{\Sigma}}{r_{\text{f}}} = \Delta q^{2}\left(1+\frac{l_{\text{c}}}{l_{\mathcal{S}}}\right) .
	\label{eqn_051g}
\end{equation}
The factor $1+l_{\text{c}}/l_{\mathcal{S}}$ is therefore precisely the enlargement of the admissible area relative to Herring equilibrium and requires neither a symmetric cusp nor equal junction mobilities. Lines of constant velocity satisfy $a+b=\text{constant}$ and the stationary condition is $a+b=0$. The kinetic and admissibility consequences of increasing facet length thus act in opposite directions. As $l_{\mathcal{S}}/l_{\text{c}}$ increases, junction drag becomes progressively less important for the migration rate, while the admissible force region contracts towards, but never below, the square obtained under Herring equilibrium. In this sense, long facets are less tolerant of variations in their surrounding network than short facets. It should be noted that the $(a,b)$ plane is a reduced representation of the normal force components. Not every point need correspond to a realizable junction geometry for a prescribed GB energy and the tangential conditions of Section~\ref{sect_3_1} are not imposed in the formulation with finite mobility.

\begin{figure}[tb!]
	\centering
	\includegraphics{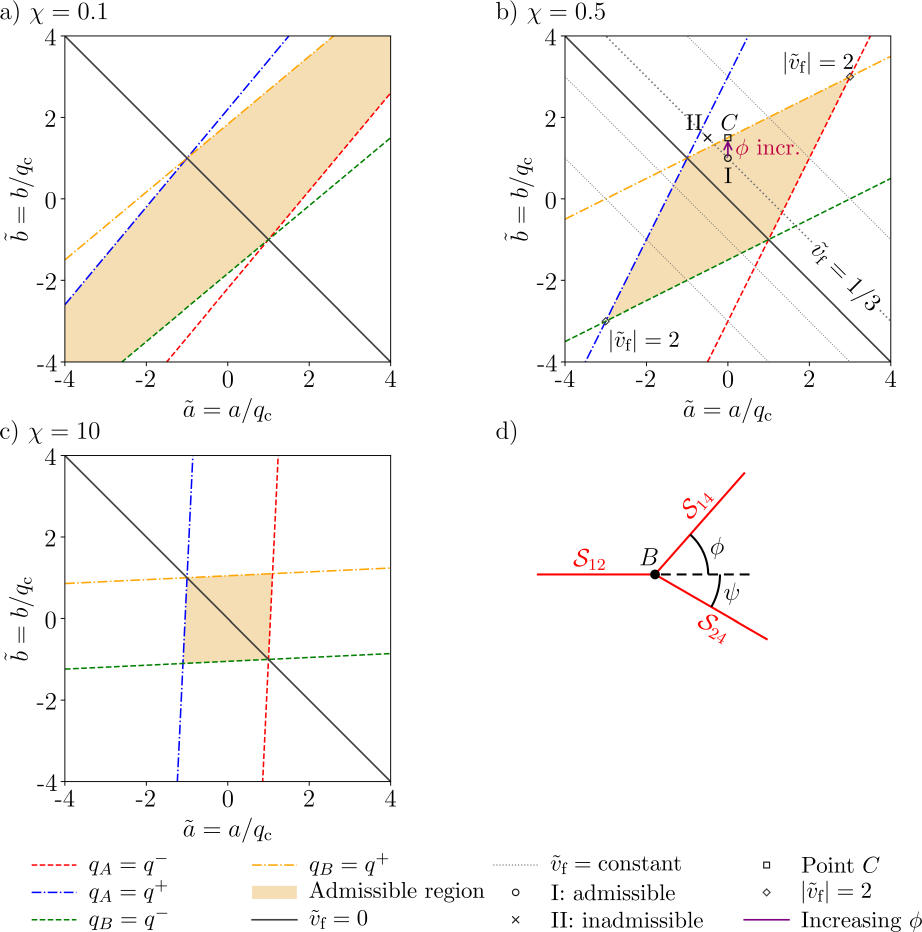}
	\caption{Admissible network force regions for a symmetric cusp $q^{\pm}=\pm q_{\text{c}}$ and equal junction resistances $r_{A}=r_{B}$. (a--c) Admissible regions in the normalized $(\tilde{a},\tilde{b})$ plane for the kinetic ratio $\chi=l_{\mathcal{S}}/l_{\text{c}}=0.1$, 0.5 and 10. The region approaches the unbounded strip $|b-a|\le2q_{\text{c}}$ when junction resistance dominates and the square $|a|\le q_{\text{c}}$, $|b|\le q_{\text{c}}$ when facet resistance dominates. Panel (b) corresponds to the case of equal resistances $r_{\text{f}}=r_{A}=r_{B}$ and additionally shows States~I and II, the point $C$ reached at the critical inclination of Section~\ref{sect_4_3}, lines of constant velocity and the path from State~I to $C$. The diagonal corners $(\tilde{a},\tilde{b})=\pm(3,3)$ correspond to the limiting speeds $\tilde{v}_{\text{f}}=\pm 2$, imposed by the cusp width. (d) Local geometry at junction $B$ used in Section~\ref{sect_4_3}, with adjoining GB tangent directions $\hat{\bm{t}}_{14}=(\cos\phi,\sin\phi)$ and $\hat{\bm{t}}_{24}=(\cos\psi,-\sin\psi)$.}
	\label{fig_02}
\end{figure}

The admissible region is shown in Fig.~\ref{fig_02} for the symmetric cusp $q^{\pm}=\pm q_{\text{c}}$ and equal junction resistances $r_{A}=r_{B}=r$, for which the kinetic ratio reduces to $\chi=l_{\mathcal{S}}/l_{\text{c}}=r_{\text{f}}/(2r)$. Eq.~(\ref{eqn_051}) then places the four vertices of the parallelogram at $(-q_{\text{c}},q_{\text{c}})$, $(q_{\text{c}},-q_{\text{c}})$ and $\pm q_{\text{c}}(1+\chi^{-1})(1,1)$. As $\chi\rightarrow 0$ the two diagonal vertices recede to infinity and the region approaches the strip $|b-a|\le 2q_{\text{c}}$, consistent with $q_{B}-q_{A}\rightarrow 0$, while as $\chi\rightarrow\infty$ it approaches the Herring equilibrium square $|a|\le q_{\text{c}}$, $|b|\le q_{\text{c}}$. The two diagonal vertices correspond to $(q_{A},q_{B})=(q^{-},q^{+})$ and $(q^{+},q^{-})$, so that their total force attains exactly the aggregate bound of Section~\ref{sect_4_1}. They provide the interpretation in force space of the velocity bound derived there.

For the intermediate case $r_{\text{f}}=r_{A}=r_{B}=r$, corresponding to $\chi=1/2$ and shown in Fig.~\ref{fig_02}b, introduce the normalized quantities $\tilde{a}=a/q_{\text{c}}$, $\tilde{b}=b/q_{\text{c}}$, $\tilde{v}_{\text{f}}=rv_{\text{f}}/q_{\text{c}}$, $\tilde{q}_{A}=q_{A}/q_{\text{c}}$ and $\tilde{q}_{B}=q_{B}/q_{\text{c}}$. Eq.~(\ref{eqn_051}) then reduces to
\begin{equation}
	\tilde{v}_{\text{f}} = \frac{\tilde{a}+\tilde{b}}{3}, \quad
	\tilde{q}_{A} = \frac{\tilde{b} - 2\tilde{a}}{3}, \quad
	\tilde{q}_{B} = \frac{2\tilde{b} - \tilde{a}}{3} ,
	\label{eqn_053}
\end{equation}
and migration at fixed facet orientation requires $|\tilde{q}_{A}|\le 1$ and $|\tilde{q}_{B}|\le 1$. Since $\Delta q=2q_{\text{c}}$ and $r_{\text{f}}=r$, the velocity bound in eq.~(\ref{eqn_048c}) reduces to $|\tilde{v}_{\text{f}}|\le 2$. These limiting values are attained at the two diagonal corners $(\tilde{a},\tilde{b})=\pm(3,3)$, where $(\tilde{q}_{A},\tilde{q}_{B})=(-1,1)$ and $(1,-1)$, respectively, so that the maximum speed is reached precisely when the endpoint components span the entire cusp interval. The bound is necessary but not sufficient for admissibility at a specified force state, since it depends only on the total force while the individual endpoint values depend on how that force is partitioned. State~I in Fig.~\ref{fig_02}b, at $(\tilde{a},\tilde{b})=(0,1)$, gives $\tilde{v}_{\text{f}}=1/3$ with $\tilde{q}_{A}=1/3$ and $\tilde{q}_{B}=2/3$, so that parallel migration is possible. State~II, at $(\tilde{a},\tilde{b})=(-1/2,3/2)$, has the same total force and hence the same velocity, but $\tilde{q}_{A}=5/6$ and $\tilde{q}_{B}=7/6$, so that the second endpoint component lies outside the admissible interval and the assumed crystallographic facet cannot realize that motion. The effective velocity law alone is therefore insufficient to determine the evolution of a faceted GB network. The distribution of the surrounding Herring forces must also be retained, because it determines whether the endpoint components required by the motion are thermodynamically admissible.

The same Cahn--Hoffman admissibility concept can also be extended to junctions where several adjoining GBs have singular orientations. Hung et al. \cite{Hung2026} identified $\Sigma 3$-$\Sigma 3$-$\Sigma 9$ junctions in Ni in which the two $\Sigma 3$ boundaries are coherent twins and the $\Sigma 9$ boundary is predominantly the symmetric $(1\bar{1}4)$ tilt orientation, and measured the associated distribution of dihedral angles. They observed that the torque contributions at these singular orientations are not known quantitatively although they may be influential. The present framework provides a way to formulate that observation quantitatively. In a section normal to the triple line, taking each $\hat{\bm{t}}_{i}$ to point away from the junction, force balance at such a junction requires $\sum_{i=1}^{3}(\gamma_{i}\hat{\bm{t}}_{i} + q_{i}\hat{\bm{n}}_{i})=0$, which is two scalar equations for the three unknown normal Herring force components $q_{i}$. For prescribed boundary directions and energies, these equations generically define a one-parameter family of $(q_{1},q_{2},q_{3})$, and the junction is admissible only if this family intersects the box $[q_{1}^{-},q_{1}^{+}]\times [q_{2}^{-},q_{2}^{+}]\times [q_{3}^{-},q_{3}^{+}]$. If the one-sided derivatives are not independently available, the construction may instead be used in inverse form, with the requirement of admissibility for the observed junction geometries constraining the corresponding admissible intervals. With additional symmetry or energetic information fixing the locations of these intervals, the measured dihedral angles may also provide bounds on their cusp widths. Applying this construction to the measured distribution is a natural extension of the present analysis. The use of triple-junction geometry to constrain interfacial energetics has precedent \cite{Adams1999}, while the present construction extends this idea to the admissible Cahn--Hoffman intervals at singular orientations.

\subsection{Geometry-driven loss of admissibility}\label{sect_4_3}
The network force variables are determined by the energies and orientations of the GBs adjoining the two terminal junctions. To make this connection explicit, consider a family of local geometries parameterized by the inclination $\phi$, in which the central facet remains at its prescribed orientation while one adjoining GB changes inclination. Choose coordinates such that the facet is horizontal, with $\hat{\bm{t}}=(1,0)$ and $\hat{\bm{n}}=(0,1)$, and let the surrounding GBs be smooth and have the same energy $\gamma_{\text{s}}$, taken to be independent of orientation, so that their Herring vectors reduce to $\bm{h}=\gamma_{\text{s}}\hat{\bm{t}}$. At junction $A$, take the two adjoining GBs to be symmetric about the facet tangent, so that their normal components cancel and $a=0$. At junction $B$, let the adjoining GBs have outward unit tangents $\hat{\bm{t}}_{14}=(\cos\phi,\sin\phi)$ and $\hat{\bm{t}}_{24}=(\cos\psi,-\sin\psi)$, measured from the positive facet tangent direction as shown in Fig.~\ref{fig_02}d. The corresponding normal resultant is
\begin{equation}
	b = \bm{H}_{B}\cdot\hat{\bm{n}} = \gamma_{\text{s}}\left(\sin\phi - \sin\psi\right) ,
	\label{eqn_071}
\end{equation}
so that a change in the inclination of one neighboring GB produces a directly determined change in the network force at end $B$. For the symmetric cusp $q^{\pm}=\pm q_{\text{c}}$, eq.~(\ref{eqn_051}) with $a=0$ gives $q_{A}=r_{A}b/r_{\Sigma}$, $q_{B}=(r_{\text{f}}+r_{A})b/r_{\Sigma}$ and $v_{\text{f}}=b/r_{\Sigma}$. For increasing positive $b$, endpoint $B$ reaches its upper admissibility limit before $A$, and setting $q_{B}=q_{\text{c}}$ gives the critical inclination
\begin{equation}
	\sin\phi_{\text{c}} = \sin\psi + \frac{q_{\text{c}}}{\gamma_{\text{s}}}\frac{r_{\Sigma}}{r_{\text{f}}+r_{A}} .
	\label{eqn_073}
\end{equation}
Provided that the right-hand side does not exceed unity, eq.~(\ref{eqn_073}) defines a geometrical limit beyond which migration at the prescribed facet orientation is no longer admissible. The critical inclination depends on the energetic quantities $q_{\text{c}}$ and $\gamma_{\text{s}}$ and also on the relative kinetic resistances of the facet and its terminal junctions.

As a numerical illustration, retain $r_{\text{f}}=r_{A}=r_{B}=r$ and choose $\psi=30^{\circ}$ and $\gamma_{\text{s}}=4q_{\text{c}}$. State~I, at $(\tilde{a},\tilde{b})=(0,1)$, then corresponds through eq.~(\ref{eqn_071}) to $\phi=\sin^{-1}(3/4)\approx48.6^{\circ}$. As $\phi$ increases, the network state moves vertically upward from State~I because $\tilde{a}=0$ remains fixed. For equal resistances, eq.~(\ref{eqn_073}) reduces to $\sin\phi_{\text{c}}=\sin\psi+3q_{\text{c}}/(2\gamma_{\text{s}})$, which gives $\phi_{\text{c}}=\sin^{-1}(7/8)\approx61.0^{\circ}$. At this configuration, denoted $C$ in Fig.~\ref{fig_02}b, $(\tilde{a},\tilde{b})=(0,3/2)$, $\tilde{q}_{A}=1/2$, $\tilde{q}_{B}=1$ and $\tilde{v}_{\text{f}}=1/2$. Endpoint $B$ has therefore reached the upper limit of the cusp while endpoint $A$ remains admissible. A further increase of $\phi$ would cause the effective kinetic law to continue predicting a finite migration velocity, but the required value of $q_{B}$ would exceed $q^{+}$ and the prescribed solution would cease to exist. The variational interpretation of these conditions is discussed further in Appendix~\ref{sect_A_4}.

For comparison, consider the limit $r_{A},r_{B}\rightarrow 0$ of the normal problem, retaining the geometrical relation in eq.~(\ref{eqn_071}). The normal force balance then reduces to the one holding under Herring equilibrium, eq.~(\ref{eqn_029}), although the corresponding configurations are not required here to satisfy the tangential part of that balance at fixed $\gamma_{\text{f}}$. Eq.~(\ref{eqn_073}) gives $\sin\phi_{\text{c}}=\sin\psi+q_{\text{c}}/\gamma_{\text{s}}=3/4$ and hence $\phi_{\text{c}}\approx48.6^{\circ}$, which is precisely the inclination corresponding to State~I. State~I is therefore marginal in the limit of vanishing junction resistance, whereas the finite junction resistance considered here extends the admissible range from $48.6^{\circ}$ to $61.0^{\circ}$. The inclination $\phi$ is used as a parameter describing changes generated by the surrounding network and no independent evolution law for the adjoining GB is assumed.

Beyond the admissibility boundary the reduced model does not determine the subsequent response, which may involve rotation, refaceting, curvature development or topological rearrangement. One possible response is the formation of an additional crystallographic facet within the original segment. The single facet may then be replaced by a multi-segment configuration, for example three segments at crystallographic orientations represented by facets of the equilibrium Wulff shape. Such refaceting would allow the overall line connecting $A$ and $B$ to change orientation while each individual segment remains at an admissible crystallographic orientation. Describing this process requires additional internal vertices and kinetic conditions and lies beyond the fixed-orientation model considered here. This is the network analogue of facet breaking and bending in crystalline curvature flow with singular energies \cite{Bellettini1999,Giga2008}, where evolution past the critical state is described by a variational inequality in which the derivative at the singular orientation enters through its subdifferential. The corresponding extension of the Rayleigh functional in Appendix~\ref{app_A} is left for future work.

\subsection{Numerical evolution of a minimal vertex configuration}\label{sect_4_4}
The preceding examples concern instantaneous configurations. To illustrate loss of admissibility in an evolving geometry, a minimal numerical calculation is considered without introducing a general model for vertex dynamics. The central facet, using the notation in Fig.~\ref{fig_01}, is represented by two moving junctions, each connected to two straight surrounding GB segments whose remote endpoints provide boundary data from the surrounding network. The facet is constrained to retain its horizontal orientation, so that $\bm{r}_{A}=(x_{A},y)$, $\bm{r}_{B}=(x_{B},y)$ and $l_{\mathcal{S}}=x_{B}-x_{A}$. The surrounding GBs are assigned the same energy $\gamma_{\text{s}}$, taken to be independent of orientation, so that $\bm{H}_{A}=\gamma_{\text{s}}(\hat{\bm{t}}_{13}+\hat{\bm{t}}_{23})$ and $\bm{H}_{B}=\gamma_{\text{s}}(\hat{\bm{t}}_{14}+\hat{\bm{t}}_{24})$, where the unit tangents point from the corresponding junction towards the remote vertices. With $\hat{\bm{t}}=(1,0)$ and $\hat{\bm{n}}=(0,1)$, the normal facet velocity follows from eq.~(\ref{eqn_040}) and the tangential junction rates from eq.~(\ref{eqn_032}), giving
\begin{equation}
	\dot{x}_{A} = M_{A}\left(\bm{H}_{A}\cdot\hat{\bm{t}} + \gamma_{\text{f}}\right), \quad
	\dot{x}_{B} = M_{B}\left(\bm{H}_{B}\cdot\hat{\bm{t}} - \gamma_{\text{f}}\right), \quad
	\dot{y} = v_{\text{f}} .
	\label{eqn_x003}
\end{equation}
At every instant the required endpoint components are evaluated from eq.~(\ref{eqn_040}) and the calculation represents migration at the prescribed facet orientation only while both satisfy eq.~(\ref{eqn_042}).

The calculation uses $l_{0}$ as the length scale, $q_{\text{c}}$ as the scale for GB energies and Herring force components, $t_{0}=l_{0}^{2}/(M_{\text{f}}q_{\text{c}})$ as the time scale and $v_{0}=M_{\text{f}}q_{\text{c}}/l_{0}$ as the velocity scale, with $\tau=t/t_{0}$ and $\tilde{v}_{\text{f}}=v_{\text{f}}/v_{0}$. The resistance scale is $r_{0}=l_{0}/M_{\text{f}}$ and the kinetic coefficients are chosen such that initially $r_{\text{f}}=r_{A}=r_{B}=r_{0}$. The surrounding GB energy is $\gamma_{\text{s}}=4q_{\text{c}}$, as in Section~\ref{sect_4_3}. Initially $\bm{r}_{A}=(0,0)$ and $\bm{r}_{B}=(l_{0},0)$ and the two surrounding GBs at $B$ have inclinations $\phi_{0}=\sin^{-1}(3/4)=48.59^{\circ}$ and $\psi=30^{\circ}$. The facet energy is $\gamma_{\text{f}}=\gamma_{\text{s}}(\cos\phi_{0}+\cos\psi)=6.110q_{\text{c}}$ and the two GBs at $A$ are symmetric about the negative facet direction with inclination $40.21^{\circ}$, which makes the tangential residual forces vanish initially. The initial normal force state is then State~I, with $a=0$, $b=q_{\text{c}}$, $q_{A}=q_{\text{c}}/3$, $q_{B}=2q_{\text{c}}/3$ and $v_{\text{f}}=v_{0}/3$. The four surrounding segments are initially assigned the length $10l_{0}$. Three remote vertices are held fixed, while the remote vertex connected to the upper GB at $B$ is moved along a prescribed circular path whose polar angle about the initial position of $B$ increases linearly from $48.59^{\circ}$ to $70^{\circ}$ over $0\le\tau\le 0.5$. Since junction $B$ moves during the calculation, this prescribed polar angle is not identical to the instantaneous inclination of the adjoining GB. The prescribed motion represents a change of the surrounding network and is not intended as an independent model for its evolution. The system is integrated with an adaptive Runge--Kutta scheme and the admissibility limit is located by root finding on $q_{B}-q^{+}$.

\begin{figure}[tb!]
	\centering
	\includegraphics{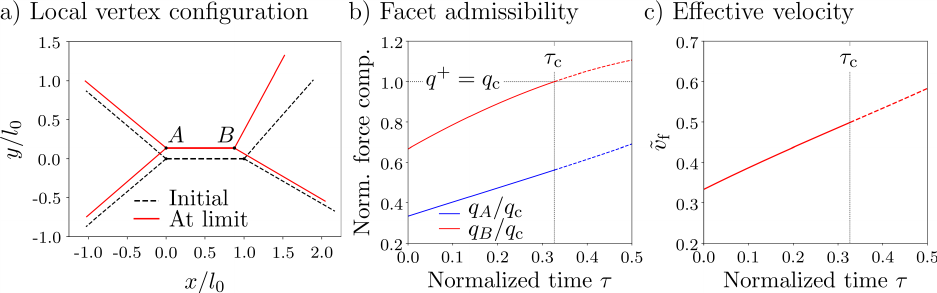}
	\caption{Numerical evolution of the minimal vertex configuration. (a) Initial configuration and configuration at the admissibility limit $\tau_{\text{c}}=0.326$. Only the local portions of the adjoining GBs are shown. (b) Endpoint Herring force components during the evolution. The calculation is terminated at the admissibility boundary $q_{B}=q^{+}$, beyond which migration at the prescribed facet orientation is no longer admissible. Dashed curves show the formal continuation obtained when the admissibility condition is ignored. (c) Facet velocity predicted by eq.~(\ref{eqn_040}). The velocity remains finite and varies smoothly through $\tau_{\text{c}}$, although the fixed facet orientation is no longer admissible beyond this point. The dashed continuation is therefore not a physical facet solution.}
	\label{fig_04}
\end{figure}

Two interpretations of the same evolution are compared in Fig.~\ref{fig_04}. In the first, eq.~(\ref{eqn_042}) is treated as an event condition and the facet solution is terminated when an endpoint component reaches the cusp limit. In the second, the migration law is formally continued without imposing admissibility. The two calculations are identical up to the critical time. The admissibility limit is reached at $\tau_{\text{c}}=0.326$, where $q_{A}=0.562q_{\text{c}}$, $q_{B}=q_{\text{c}}$, $l_{\mathcal{S}}=0.878l_{0}$ and $v_{\text{f}}=0.499v_{0}$. The instantaneous inclination of the upper adjoining GB is then $61.6^{\circ}$, close to the $61.0^{\circ}$ obtained from the static construction in Section~\ref{sect_4_3}, the small difference resulting from the simultaneous motion of the junctions and the associated changes in facet length and surrounding geometry. Note that the facet shortens during the evolution, so that $\chi$ decreases and the admissible region of Section~\ref{sect_4_2} in fact expands. The network force state nevertheless reaches its boundary, because it moves outward faster than the region grows.

The same calculation gives the relative magnitude of the two kinematic contributions. The ratio $|\dot{l}_{\mathcal{S}}|/|v_{\text{f}}|$ vanishes at $\tau=0$, because the initial configuration is constructed so that the tangential residual forces vanish, and then increases through unity at $\tau\approx 0.19$ to 1.51 at $\tau_{\text{c}}$. Over the admissible portion of the evolution, the facet shortens by $0.122 l_{0}$ while translating $0.137 l_{0}$, giving a cumulative ratio of 0.90. Lateral change of facet extent and normal translation are therefore of comparable magnitude over most of the evolution, consistent with the comparable magnitudes of lateral and normal migration reported for $\alpha$-Fe by Xu et al. \cite{Xu2024}. The ratio obtained here is set by the prescribed motion of the remote vertex and is not a prediction of the model. It nevertheless demonstrates that the coupled facet and junction kinematics can produce lateral and normal contributions of comparable magnitude.

If the admissibility condition is ignored, the effective velocity law continues smoothly and gives $q_{B}=1.106q_{\text{c}}$ and $v_{\text{f}}=0.583v_{0}$ at $\tau=0.5$, even though $q_{B}>q^{+}$. The continued trajectory therefore no longer represents migration of the prescribed crystallographic facet. This example demonstrates dynamically the distinction identified in Section~\ref{sect_4_2}, namely that the scalar migration law can remain regular after the endpoint Herring force required by that motion has become thermodynamically inadmissible. Eq.~(\ref{eqn_042}) is consequently not an auxiliary restriction on the velocity law, but an essential existence condition for migration at the prescribed facet orientation.

\section{From a faceted description to curvature flow}\label{sect_05}
The finite facet relation also contains the conventional local curvature law as a refinement limit. This should be understood as a consistency limit of the capillary formulation, rather than as implying that a finite physical facet ceases to be a singular crystallographic orientation simply because its length becomes small.

Consider a short portion of a smooth GB of arc length $l_{i}$, represented by a planar segment $\mathcal{S}_{i}$ with unit tangent $\hat{\bm{t}}_{i}$ directed from endpoint $A$ to endpoint $B$ and unit normal $\hat{\bm{n}}_{i}$, and let $\bm{h}^{A}_{i}$ and $\bm{h}^{B}_{i}$ denote the Herring vectors at the two ends. The average capillary driving force over the segment can be written in finite difference form as
\begin{equation}
	\bar{P}_{i} = \frac{1}{l_{i}} \left(\bm{h}^{B}_{i}-\bm{h}^{A}_{i}\right)\cdot\hat{\bm{n}}_{i} .
	\label{eqn_056}
\end{equation}
For a crystallographic facet this is exact and equivalent to eq.~(\ref{eqn_018}), since the tangent and normal are constant along the segment so that only the difference between the two normal components contributes. For a smooth GB energy the Herring vector in eq.~(\ref{eqn_004}) is instead unique and varies continuously with orientation, and for a twice differentiable energy $d\hat{\bm{t}}/d\beta=\hat{\bm{n}}$ and $d\hat{\bm{n}}/d\beta=-\hat{\bm{t}}$ give
\begin{equation}
	\frac{d\bm{h}}{d\beta} = \left(\gamma + \gamma_{,\beta\beta}\right)\hat{\bm{n}} = \Gamma\hat{\bm{n}} , \quad
	\frac{d\bm{\xi}}{d\beta} = -\Gamma\hat{\bm{t}} .
	\label{eqn_059}
\end{equation}
If the endpoint orientations differ by $\Delta\beta_{i}$, then $\bm{h}_{i}^{B}-\bm{h}_{i}^{A}=\Gamma_{i}\hat{\bm{n}}_{i}\Delta\beta_{i}+o(\Delta\beta_{i})$, where the quantities on the right-hand side are evaluated at the local orientation of the limiting smooth GB. Substitution into eq.~(\ref{eqn_056}) gives $\bar{P}_{i}=\Gamma_{i}\Delta\beta_{i}/l_{i}+o(1)$ and, for a sequence of planar segments converging to a smooth curve, $\Delta\beta_{i}/l_{i}\rightarrow d\beta/ds=\kappa$ and therefore $\bar{P}_{i}\rightarrow\Gamma\kappa$. If the segment mobility approaches the corresponding mobility $M$ of a smooth interface, the kinetic relation $v_{i}=M_{i}\bar{P}_{i}$ becomes the conventional anisotropic curvature flow law $v_{\text{n}}=M\Gamma\kappa$.

For an energy with a cusp at $\beta_{\text{f}}$, eq.~(\ref{eqn_059}) has a corresponding distributional interpretation. The derivative $\gamma_{,\beta}$ has a jump $\Delta q$, so the stiffness contains a singular contribution of total weight $\Delta q$ at the facet orientation and integration across the cusp gives the jump in the Cahn--Hoffman vector identified in Section~\ref{sect_2_2}. Smooth changes of orientation therefore accumulate the regular part of the stiffness, whereas the cusp carries a finite singular weight. The relation for a finite facet in eq.~(\ref{eqn_018}) and the smooth limit are two manifestations of the same Cahn--Hoffman force description, consistent with the classical treatments of Herring and Taylor \cite{Herring1951,Taylor2002b}.

The preceding limit assumes that no finite kinetic resistance remains at the intermediate vertices of the refined representation. This point follows directly from the results of Sections~\ref{sect_03} and \ref{sect_04}. If those vertices are assigned effective mobilities $M_{A,i}$ and $M_{B,i}$, the analogue of the crossover relation for segment $i$ is
\begin{equation}
	v_{i} \approx \frac{M_{i}\Gamma_{i}\kappa_{i}}{1 + l_{\text{c},i}/l_{i}} , \quad
	l_{\text{c},i} = M_{i}\left(\frac{1}{M_{A,i}} + \frac{1}{M_{B,i}}\right) ,
	\label{eqn_068}
\end{equation}
where the effective normal endpoint resultants satisfy $a_{i}+b_{i}=\hat{\bm{n}}_{i}\cdot(\bm{h}_{i}^{B}-\bm{h}_{i}^{A})=\Gamma_{i}\kappa_{i}l_{i}+o(l_{i})$. Conventional curvature flow is therefore recovered provided $l_{\text{c},i}/l_{i}\rightarrow 0$, which includes $M_{A,i},M_{B,i}\rightarrow\infty$. If a finite physical junction resistance is retained while $l_{i}\rightarrow 0$, then $l_{\text{c},i}/l_{i}$ does not vanish and the motion remains influenced by junction resistance rather than converging to standard curvature flow.

This separates two conceptually different uses of a faceted description. When short segments and their connecting vertices are introduced merely as a geometrical representation of a smooth GB, the vertices should not carry an independent finite kinetic resistance and the local curvature law is recovered. For actual crystallographic facets bounded by physical GB junctions, the junction kinetics of Section~\ref{sect_03} remain operative and the nonlocal endpoint force description must be retained. The smooth and faceted formulations are therefore not competing capillary laws, but two limits of the same Cahn--Hoffman force description.

\section{Conclusions}\label{sect_concl}
This work has examined the capillary migration of a finite crystallographic grain boundary (GB) facet embedded in a two-dimensional GB network. The analysis builds on the established Cahn--Hoffman and Herring description of anisotropic interfaces and on the crystalline curvature relation for finite facets, according to which the normal Herring force component carried by a geometrically flat facet need not be the same at its two endpoints. The difference between the admissible endpoint components determines the facet capillary driving force through $\bar{P}_{\text{f}}=(q_{B}-q_{A})/l_{\mathcal{S}}$.

The main result is that, for a facet bounded by two triple junctions, the surrounding network determines these endpoint components. Under Herring equilibrium they are fixed directly by the normal components of the adjoining network forces, whereas for terminal junctions with finite mobility they are determined dynamically by the coupled kinetics of the facet and the junctions. The resulting migration law contains the kinetic resistances of the facet and both junctions in additive form, with their relative importance governed by the ratio between the facet length and the crossover length $l_{\text{c}}$, which is the facet analogue of the established reduced mobility parameter for triple junctions. The corresponding values of $q_{A}$ and $q_{B}$ must remain within the range admitted by the cusp in the facet energy. Finite junction mobility therefore affects not only the migration rate but also the range of surrounding force states for which motion at the prescribed facet orientation is possible. Three consequences of this distinction have no counterpart in a local curvature description:
\begin{enumerate}
	\item The migration velocity depends only on the total normal network force, whereas facet admissibility depends on how that force is distributed between the two endpoints. Two network configurations may consequently produce the same facet velocity while differing in whether the crystallographic facet can persist, so that an effective velocity law alone is insufficient to determine the evolution of a faceted GB network. The numerical evolution in Section~\ref{sect_4_4} demonstrates this directly, since the effective velocity remains regular as an endpoint component reaches its cusp limit and the migration at the prescribed facet orientation is no longer possible.
	\item For a fixed instantaneous network force state, the endpoint components obtained with finite junction mobility are convex combinations of their values under Herring equilibrium. Finite junction resistance can therefore enlarge the admissible region in network force space, but cannot render inadmissible a state that was admissible under Herring equilibrium. The area of that region is $\Delta q^{2}(1+l_{\text{c}}/l_{\mathcal{S}})$ and contracts monotonically towards the square obtained under Herring equilibrium as the facet length increases. The regime in which junction drag matters least for the migration rate is thus also the regime in which persistence of the facet is most restrictive with respect to the surrounding force state.
	\item The cusp width $\Delta q$ imposes the intrinsic bound $|\bar{P}_{\text{f}}|\le\Delta q/l_{\mathcal{S}}$ and, for the linear facet kinetics considered here, $|v_{\text{f}}|\le M_{\text{f}}\Delta q/l_{\mathcal{S}}$. This maximum speed at fixed facet orientation is independent of the mobilities of the terminal junctions.
\end{enumerate}
A geometrical example shows how the surrounding network can drive an endpoint component to its cusp limit at an explicit critical inclination, governed jointly by the GB energetics and the relative kinetic resistances. The formulation is also consistent with conventional anisotropic curvature flow. When a smooth boundary is represented by increasingly short planar segments, the finite difference of endpoint Herring forces approaches the local derivative $\Gamma\kappa$ and the classical law is recovered provided that junction resistance becomes negligible on the refinement scale. This clarifies the distinction between refining a geometrical representation of a smooth interface and shortening an actual crystallographic facet bounded by physical junctions.

These results bear on the observation that motivated the present work. Bhattacharya et al. \cite{Bhattacharya2021} reported no statistically significant correlation between local GB velocity and mean curvature in Ni polycrystals. The present analysis identifies one contribution to such a decorrelation that is thermodynamic and geometrical in origin. For a crystallographic facet the migration rate is set by the total normal Herring force transmitted from the adjoining boundaries and by the facet length, while the local curvature vanishes identically. Two facets with the same geometric curvature, namely zero, may therefore migrate at different rates set entirely by their surrounding networks. Facets can consequently contribute a spread of velocities at a single value of the curvature. The same kinematics also permits lateral change of facet extent, driven by the tangential force residuals at the terminal junctions rather than by local curvature. A related effect can also arise for smooth GB segments when finite junction resistance remains relevant on the segment scale. In the short-segment description of Section~\ref{sect_05}, eq.~(\ref{eqn_068}) introduces an additional factor that depends on segment length rather than curvature and can suppress the velocity despite finite curvature. This mechanism is distinct from the coupling between migration, shear and internal stress emphasized by Qiu et al. \cite{Qiu2025}. Assessing its magnitude in a real polycrystal requires the three-dimensional extension noted below, together with estimates of the fraction of boundaries at singular orientations and of $l_{\text{c}}$ relative to typical facet lengths.

The present model is deliberately restricted to facets in two dimensions, scalar facet and junction mobilities and motion at fixed crystallographic orientation. It does not determine the subsequent evolution once an endpoint component leaves its admissible range. Possible extensions include facets in three dimensions bounded by triple lines, anisotropic junction kinetics and extension of the local formulation in Section~\ref{sect_4_4} to complete GB networks, using either a general vertex framework \cite{Mellbin2017} or level set methods \cite{Hallberg2013c,Hallberg2019}. The vertex approach is particularly tractable because junction degrees of freedom are explicit.

\section{Acknowledgment}\label{sect_ack}
GSR acknowledges support by the National Science Foundation under DMREF Grant No. 2118945.

\appendix

\section{Variational derivation of the coupled kinetics of the facet and junctions}\label{app_A}
The kinetic relations introduced in Section~\ref{sect_03} can be obtained from a principle of energy dissipation. This provides a complementary interpretation of the endpoint Herring force components $q _{A}$ and $q_{B}$. In addition to their thermodynamic meaning as admissible components of the Herring vector at the cusp in the facet energy, they act as reaction forces that enforce the kinematic compatibility required for facet migration at fixed orientation.

Consider the configuration of Fig.~\ref{fig_01} at a fixed instant. The geometrical quantities $l_{\mathcal{S}}$, $\hat{\bm{t}}$ and $\hat{\bm{n}}$, together with the surrounding force resultants $\bm{H}_{A}$ and $\bm{H}_{B}$, are regarded as known at that instant. Let $\bm{v}_{A}$ and $\bm{v}_{B}$ denote the velocities of the two terminal junctions and let $v_{\text{f}}$ denote the migration velocity of the facet in the normal direction $\hat{\bm{n}}$. All energies and dissipation expressions below are stated per unit out-of-plane thickness.

\subsection{Rate of interfacial free energy}
The surrounding GBs at each junction are oriented away from the junction, according to the convention of Section~\ref{sect_3_1}. From the endpoint contribution in eq.~(\ref{eqn_007}), the part of the rate of free energy associated with motion of junctions $A$ and $B$ is $\dot{E}_{\text{surr}}=-\bm{H}_{A}\cdot\bm{v}_{A}-\bm{H}_{B}\cdot\bm{v}_{B}$. Only the terms conjugate to the terminal junction velocities are retained here. The distributed capillary contributions from the interiors of the adjoining GBs are not assumed to vanish, but constitute separate terms governing evolution of the GB geometry in a variational formulation for a full network. The present reduced problem treats the instantaneous endpoint resultants as inputs from that surrounding evolution.

The energy of the central facet is $E_{\text{f}}=\gamma_{\text{f}}l_{\mathcal{S}}$ and, since the facet orientation is fixed, $\gamma_{\text{f}}$ remains constant. The kinematic relation in eq.~(\ref{eqn_033}) gives $\dot{l}_{\mathcal{S}}=\hat{\bm{t}}\cdot(\bm{v}_{B}-\bm{v}_{A})$ and hence $\dot{E}_{\text{f}}=\gamma_{\text{f}}\hat{\bm{t}}\cdot(\bm{v}_{B}-\bm{v}_{A})$. The part of the rate of interfacial energy that depends on the two junction velocities is therefore
\begin{equation}
	\dot{E} = -\left(\bm{H}_{A} + \gamma_{\text{f}}\hat{\bm{t}}\right)\cdot\bm{v}_{A} -
	\left(\bm{H}_{B} - \gamma_{\text{f}}\hat{\bm{t}}\right)\cdot\bm{v}_{B} .
	\label{eqn_A006}
\end{equation}
Notice that a parallel displacement of the facet does not by itself change $E_{\text{f}}$, because its length and orientation remain unchanged. The normal capillary driving of the facet instead emerges through the compatibility conditions coupling its motion to the terminal junctions.

\subsection{Dissipation and kinematic constraints}
For scalar isotropic junction mobilities $M_{A}$ and $M_{B}$, the dissipation potential associated with junction motion is quadratic. This follows from the assumed linear mobility laws, since a kinetic relation $v=MF$ has dissipative force $F=v/M$ and a potential satisfying $\partial\Phi/\partial v=F$ is $\Phi=v^{2}/(2M)$. The local potential for normal facet migration with mobility $M_{\text{f}}$ is likewise $v_{\text{f}}^{2}/(2M_{\text{f}})$ per unit facet length, so that uniform migration over a facet of length \(l_{\mathcal S}\) contributes $l_{\mathcal{S}}v_{\text{f}}^{2}/(2M_{\text{f}})$. The total dissipation potential is thus
\begin{equation}
	\Phi = \frac{|\bm{v}_{A}|^{2}}{2M_{A}} + \frac{|\bm{v}_{B}|^{2}}{2M_{B}} + \frac{l_{\mathcal{S}}}{2M_{\text{f}}}v_{\text{f}}^{2} .
	\label{eqn_A009}
\end{equation}
Migration at fixed facet orientation requires both terminal junctions to have the same normal velocity as the facet, giving the two kinematic constraints
\begin{equation}
	\bm{v}_{A}\cdot\hat{\bm{n}} - v_{\text{f}} = 0, \quad
	\bm{v}_{B}\cdot\hat{\bm{n}} - v_{\text{f}} = 0 ,
	\label{eqn_A010}
\end{equation}
which are equivalent to the fixed orientation condition $\dot{\beta}=0$ together with the definition of the common facet velocity in eq.~(\ref{eqn_036}). Introduce Lagrange multipliers $\lambda_{A}$ and $\lambda_{B}$ for these constraints. Following Onsager's variational principle for linear dissipative kinetics \cite{Onsager1931b,Doi2011}, define the constrained Rayleigh functional
\begin{equation}
	\mathcal{R} = \Phi + \dot{E} + \lambda_{A}\left(\bm{v}_{A}\cdot\hat{\bm{n}} - v_{\text{f}}\right) + \lambda_{B}\left(\bm{v}_{B}\cdot\hat{\bm{n}} - v_{\text{f}}\right) .
	\label{eqn_A011}
\end{equation}
At a given instantaneous configuration, the kinetic rates follow from stationarity of $\mathcal{R}$ with respect to $\bm{v}_{A}$, $\bm{v}_{B}$, $v_{\text{f}}$, $\lambda_{A}$ and $\lambda_{B}$. Variation with respect to the junction velocities gives
\begin{equation}
	\frac{\bm{v}_{A}}{M_{A}} - \bm{H}_{A} - \gamma_{\text{f}}\hat{\bm{t}} + \lambda_{A}\hat{\bm{n}} = \bm{0} , \quad
	\frac{\bm{v}_{B}}{M_{B}} - \bm{H}_{B} + \gamma_{\text{f}}\hat{\bm{t}} + \lambda_{B}\hat{\bm{n}} = \bm{0} ,
	\label{eqn_A012}
\end{equation}
variation with respect to $v_{\text{f}}$ gives $l_{\mathcal{S}}v_{\text{f}}/M_{\text{f}}-\lambda_{A}-\lambda_{B}=0$ and variation with respect to the multipliers recovers the constraints in eq.~(\ref{eqn_A010}). Comparison of eq.~(\ref{eqn_A012}) with the endpoint Herring vectors in eq.~(\ref{eqn_026}) requires $q_{A}=-\lambda_{A}$ and $q_{B}=\lambda_{B}$, which makes the connection to the endpoint components used in the main text apparent. With these definitions, eq.~(\ref{eqn_A012}) becomes
\begin{equation}
	\bm{v}_{A} = M_{A}\left(\bm{H}_{A} + \bm{h}_{\text{f}}^{A}\right), \quad
	\bm{v}_{B} = M_{B}\left(\bm{H}_{B} - \bm{h}_{\text{f}}^{B}\right) ,
	\label{eqn_A017}
\end{equation}
which are precisely the junction kinetic relations in eq.~(\ref{eqn_032}), while the stationarity condition for $v_{\text{f}}$ gives $l_{\mathcal{S}}v_{\text{f}}/M_{\text{f}}=q_{B}-q_{A}$, which recovers eq.~(\ref{eqn_039}). The two endpoint Herring force components are therefore not independent additional kinetic assumptions. They arise as the reaction forces associated with the requirement that the two junctions and the facet share a common normal migration velocity.

\subsection{Reduction to the scalar migration law}
Projecting eq.~(\ref{eqn_A017}) onto $\hat{\bm{n}}$ and using $a=\bm{H}_{A}\cdot\hat{\bm{n}}$ and $b=\bm{H}_{B}\cdot\hat{\bm{n}}$, together with the constraints in eq.~(\ref{eqn_A010}), gives
\begin{equation}
	v_{\text{f}} = M_{A}\left(a+q_{A}\right), \quad
	v_{\text{f}} = M_{B}\left(b-q_{B}\right) ,
	\label{eqn_A020}
\end{equation}
which together with eq.~(\ref{eqn_039}) recovers the coupled migration law in eq.~(\ref{eqn_040}). The additive resistance structure can also be seen directly by reducing the Rayleigh functional to the common normal motion. After imposing the constraints, write $\bm{v}_{A}=u_{A}\hat{\bm{t}}+v_{\text{f}}\hat{\bm{n}}$ and $\bm{v}_{B}=u_{B}\hat{\bm{t}}+v_{\text{f}}\hat{\bm{n}}$. The tangential rates decouple from $v_{\text{f}}$ and the constraint terms vanish identically, so that the part of eq.~(\ref{eqn_A011}) governing the common normal velocity becomes
\begin{equation}
	\mathcal{R}_{\text{n}}(v_{\text{f}}) = \frac{1}{2}\left(\frac{1}{M_{A}} + \frac{1}{M_{B}} + \frac{l_{\mathcal{S}}}{M_{\text{f}}} \right)v_{\text{f}}^{2} - \left(a+b\right)v_{\text{f}} .
	\label{eqn_A023}
\end{equation}
Stationarity, $\partial\mathcal{R}_{\text{n}}/\partial v_{\text{f}}=0$, immediately gives eq.~(\ref{eqn_040}), so that the appearance of the three kinetic resistances in series is a direct consequence of the constrained energy dissipation principle. At the stationary solution, multiplication of eq.~(\ref{eqn_040}) by $v_{\text{f}}$ gives $(a+b)v_{\text{f}}=\mathcal{D}_{\text{n}}\ge 0$ for positive mobilities, where the left-hand side is the rate of free energy decrease driving the common normal motion and $\mathcal{D}_{\text{n}}=v_{\text{f}}^{2}(1/M_{A}+1/M_{B}+l_{\mathcal{S}}/M_{\text{f}})$ is the corresponding dissipated power, as required by the dissipative formulation.

\subsection{Admissibility of the constraint forces}\label{sect_A_4}
The variational problem above enforces only the kinematic equality constraints in eq.~(\ref{eqn_A010}). These do not place bounds on the corresponding Lagrange multipliers and hence do not by themselves restrict the resulting values of $q_{A}$ and $q_{B}$. For a crystallographic facet, however, these reaction forces also have the thermodynamic meaning of endpoint Herring force components and must therefore lie within the admissible interval, $q^{-}\le q_{A}\le q^{+}$ and $q^{-}\le q_{B}\le q^{+}$. Using eq.~(\ref{eqn_040}), these requirements become the admissibility conditions in eq.~(\ref{eqn_042}).

The variational interpretation therefore separates two logically distinct requirements. The stationarity of the Rayleigh functional determines the migration rate and the reaction forces required to enforce facet motion at fixed orientation. The cusp interval then determines whether those reaction forces can be supplied by an admissible Cahn--Hoffman vector at each facet endpoint. If either value lies outside $[q^{-},q^{+}]$, the constrained kinetic solution still exists algebraically, but it no longer corresponds to a crystallographic facet at the prescribed orientation.

In the limiting case $M_{A},M_{B}\rightarrow\infty$, eq.~(\ref{eqn_A020}) gives $q_{A}\rightarrow -a$ and $q_{B}\rightarrow b$, which recovers the endpoint components determined under Herring equilibrium in eq.~(\ref{eqn_029}). The formulation with finite mobility can therefore be viewed as the dissipative extension of the equilibrium problem of determining the endpoint components.

\small
\bibliography{manuscript}
\normalsize

\end{document}